\documentclass[12pt]{article}
\usepackage[a4paper,margin=1in]{geometry}
\usepackage[T1]{fontenc}
\usepackage[utf8]{inputenc}
\usepackage{amsmath}
\usepackage{newtxtext,newtxmath}
\usepackage{bm}
\usepackage{graphicx}
\usepackage{booktabs}
\usepackage{array}
\usepackage{microtype}
\usepackage{xcolor}
\usepackage{hyperref}
\newcommand{\orcidlink}[1]{\href{https://orcid.org/#1}{\textcolor[RGB]{82,150,30}{\textsf{\bfseries\footnotesize iD}}}}
\usepackage{caption}
\usepackage{subcaption}
\usepackage{float}
\usepackage{placeins}
\usepackage{siunitx}
\usepackage[backend=biber,style=numeric-comp,sorting=none,maxbibnames=12,giveninits=true,doi=true,url=true,eprint=true]{biblatex}
\AtBeginBibliography{\small}
\definecolor{DarkBlue}{RGB}{0,55,115}
\hypersetup{colorlinks=true,linkcolor=DarkBlue,citecolor=DarkBlue,urlcolor=DarkBlue}
\newcommand{\Delf}{\Delta_f}
\newcommand{\DelB}{\Delta_B}
\newtheorem{proposition}{Proposition}

\title{\bfseries Far-field consistency of a separable rotating black-hole metric in a dark-matter spike}
\author{Mohsen Fathi\,\orcidlink{0000-0002-1602-0722}\thanks{Corresponding author: \href{mailto:mohsen.fathi@ucentral.cl}{mohsen.fathi@ucentral.cl}}\\[0.35em]
\small Centro de Investigaci\'on en Ciencias del Espacio y F\'isica Te\'orica (CICEF),\\[-0.15em]
\small Universidad Central de Chile, La Serena 1710164, Chile}
\date{}

\begin{document}
\maketitle

\begin{abstract}
Can a finite-mass spherical halo be extended to a rotating black hole with finite total angular momentum? We study the separable metric of Yue, Zhao and Qian, where one radial function controls both the spherical lapse and the rotational cross term. For a spherical seed with the stated boundary conditions, the radial null energy condition implies $\kappa>0$ if it is strict on a set of nonzero measure. We derive the necessary condition $a\kappa=0$ for an isolated exterior with finite angular momentum. Even if the spherical halo is truncated and has a Schwarzschild exterior, the same rotating prescription produces a nonvacuum exterior. Normalizing the spherical time before rotation gives a Kerr exterior but changes the imposed inner Kerr boundary condition. For the original branch, the azimuthal momentum density falls more slowly than the energy density. The matter rest frame is lost at finite radius, with azimuthal null energy condition violation beyond the transition, and the Komar angular momentum diverges linearly. In our extended-halo benchmark the equatorial Type-I transition is at $3.62\times10^5M$, with frame-dragging and Komar angular momentum reversals at $23.72M$ and $36.25M$. The original model's example gives corresponding radii near $315M$, $11M$, and $20M$. The benchmark satisfies the tested energy conditions on the grid up to $3\times10^5M$. The criterion tests whether this rotating construction can describe an isolated system.
\end{abstract}


\section{Introduction}
\label{sec:intro}
The Kerr metric describes a rotating black hole in vacuum. In a galactic nucleus, surrounding matter can modify the geometry and the motion of light and particles. Dark matter is of particular interest because the central black hole may steepen its density profile and form a spike \cite{GondoloSilk1999,SadeghianFerrerWill2013,FerrerRosaWill2017}. To attribute a change in an orbit or an image to dark matter, one needs a metric that can represent the intended matter distribution. The metric must also be consistent with its intended source.

Spherical halo models offer a starting point because the Einstein equations relate their mass and pressure profiles directly to the metric \cite{CardosoEtAl2022,FigueiredoMaselliCardoso2023,MaedaCardosoWang2025,Jusufi2023,Bolokhov2026,Pantig2026,XiongLi2026}. Extending such a model to finite spin is a separate problem. Studies of stationary matter and separable rotating geometries address the relation between geometry and source \cite{KocherlakotaNarayan2024,FernandesCardoso2025,KocherlakotaNarayan2025}. Other studies explore the geometry and optical properties of rotating black holes in dark matter environments \cite{XuHouWang2018,HouXuWang2018,JusufiEtAl2019,PantigRodulfo2020,Nampalliwar2021,XuWangTang2021,AnjumAfrinGhosh2023,CapozzielloEtAl2025}. Separable metrics simplify the calculation of orbits and light propagation. The question is whether the rotating extension also preserves the physical interpretation of the spherical source.

The construction of Yue, Zhao and Qian \cite{YueZhaoQian2026} is especially useful for examining this question. It gives a separable rotating metric for a general spherical mass profile, with an inner cutoff of the central spike. The authors describe the geometry as asymptotically flat. Their Eq.~(36) gives a necessary density falloff condition, while Eqs.~(46)--(47) identify a linear term in $q(r)$. The density condition does not test the rotational sector. In spherical symmetry, the linear term can be absorbed into a constant rescaling of time. We ask whether using the same $q(r)$ in the rotational cross term allows a finite-mass halo to have finite total angular momentum. This question concerns the rotating prescription rather than a particular halo profile.

We establish a link between the radial null energy condition (NEC) of the seed, the asymptotic rotational term, and the angular momentum of the extended geometry. The necessary condition is $a\kappa=0$, where $a$ is the spin parameter and $\kappa=-\lim_{r\to\infty}q(r)/r$. It can be tested before calculating the full rotating stress tensor. We then show why cutting off the halo at a finite radius cannot remove the tail while keeping the same rotating prescription and inner Kerr boundary condition. We use the stress tensor and angular momentum to find the relevant radial scales for the original model's parameters and for a more extended halo.

Section~\ref{sec:geometry} gives the seed criterion. Section~\ref{sec:farfield} derives its consequences for the exterior, the matter rest frame and the angular momentum, and evaluates the relevant radial scales. Section~\ref{sec:discussion} discusses the implications for rotating halo models.

\section{Geometry and source closure}
\label{sec:geometry}
We use geometrized units $G=c=1$ and measure lengths in units of the central black-hole mass $M$. The rotating metric of Ref.~\cite{YueZhaoQian2026} is
\begin{align}
 ds^2={}&\left(-1+\frac{f(r)}{\Sigma}\right)dt^2
 +\frac{\Sigma}{r^2+a^2-B(r)}dr^2+\Sigma d\theta^2 \nonumber\\
 &+\sin^2\theta\left(r^2+a^2+\frac{a^2 f(r)\sin^2\theta}{\Sigma}\right)d\phi^2
 -\frac{2af(r)\sin^2\theta}{\Sigma}dt\,d\phi,
\label{eq:metric}
\end{align}
where
\begin{equation}
 \Sigma=r^2+a^2\cos^2\theta,
 \qquad B(r)=2m(r)r,
 \qquad f(r)=2q(r)r.
\end{equation}
We also define
\begin{equation}
 \Delf=r^2+a^2-f(r),
 \qquad
 \DelB=r^2+a^2-B(r).
\end{equation}
The Kerr limit is $m=q=M$.

The spike mass profile used for the numerical examples is
\begin{equation}
 m(r)=M+M_H\left(\frac{r}{r_{\rm SP}+r}\right)^\alpha
 \left(1-\frac{r_{\rm in}}{r}\right)^2,
 \qquad r\ge r_{\rm in},
\label{eq:massprofile}
\end{equation}
with $m=M$ inside $r_{\rm in}$. We use $r_{\rm in}=r_{\rm ISCO}^{\rm pro}(a)$, following the parent model. This is a phenomenological cutoff and not a unique capture boundary for a collisionless Kerr distribution \cite{SadeghianFerrerWill2013,FerrerRosaWill2017}.

The relation between $m$ and $q$ is
\begin{equation}
 q'(r)=\frac{m(r)-q(r)}{2m(r)-r},
 \qquad q(r_{\rm in})=M.
\label{eq:qode}
\end{equation}
Its source meaning follows directly from the spherical seed
\begin{equation}
 ds^2=-\left(1-\frac{2q}{r}\right)dt^2
 +\frac{dr^2}{1-2m/r}+r^2d\Omega^2.
\label{eq:spherical}
\end{equation}
For this metric,
\begin{equation}
 8\pi p_r=\frac{2}{r^3}\left[-m+
 \frac{(r-2m)(q-rq')}{r-2q}\right].
\label{eq:pr_spherical}
\end{equation}
Thus Eq.~\eqref{eq:qode} is equivalent to $G^r{}_r=8\pi p_r=0$ in the spherical seed.

Define
\begin{equation}
 \delta(r)=m(r)-q(r),
 \qquad
 u(r)=\frac{\delta(r)}{r-2m(r)}.
\label{eq:u}
\end{equation}
Equation~\eqref{eq:qode} gives the exact identity
\begin{equation}
 u'(r)=\frac{m'(r)\,[r-2q(r)]}{[r-2m(r)]^2}.
\label{eq:uprime}
\end{equation}
For a nondecreasing halo profile in a horizon-free region, $u$ is nondecreasing. More generally, without imposing $p_r=0$, the spherical Einstein equations give
\begin{equation}
 4\pi r^2(\rho+p_r)=\frac{(r-2m)u'}{1+2u}.
\label{eq:general_nec_u}
\end{equation}
Equivalently,
\begin{equation}
 \frac{d}{dr}\ln(1+2u)=
 \frac{8\pi r^2(\rho+p_r)}{r-2m}.
\label{eq:logu}
\end{equation}
With $u(r_{\rm in})=0$, integration gives
\begin{equation}
 \kappa=\frac12\left[\exp(I_\infty)-1\right],\qquad
 I_\infty=\int_{r_{\rm in}}^\infty
 \frac{8\pi r^2(\rho+p_r)}{r-2m}\,dr,
\label{eq:kappa_closed_general}
\end{equation}
whenever the integral converges. Under the radial NEC, $\kappa>0$ if $\rho+p_r>0$ on a set of nonzero measure. For the parent branch $p_r=0$ and $\rho=m'/(4\pi r^2)$, so
\begin{equation}
 \kappa=\frac12\left[\exp\left(2\int_{r_{\rm in}}^\infty
 \frac{m'}{r-2m}\,dr\right)-1\right].
\label{eq:kappa_closed_parent}
\end{equation}
The finite-mass expansion used below makes this integral convergent.

\begin{proposition}[NEC-driven rotating tail]\label{prop:tail}
Consider the spherical seed in Eq.~\eqref{eq:spherical} outside a horizon, with $r-2m>0$, $1+2u>0$, and $u(r_{\rm in})=0$. Assume the radial NEC of the spherical seed, $\rho+p_r\ge0$, that $m/r\to0$ as $r\to\infty$, and that the integral $I_\infty$ in Eq.~\eqref{eq:kappa_closed_general} converges. If $\rho+p_r>0$ on a set of nonzero measure, then $\kappa>0$ and $q/r\to-\kappa$. For the parent $p_r=0$ branch, the finite-mass asymptotic form
\begin{equation}
 m(r)=M_\infty-\frac{C_m}{r}+O(r^{-2}),
 \qquad m'(r)=\frac{C_m}{r^2}+O(r^{-3}),
\label{eq:prop_massfall}
\end{equation}
ensures this convergence. For the rotating extension in Eq.~\eqref{eq:metric}, with constant $a\ne0$ and the same function $f(r)=2q(r)r$ entering $g_{tt}$ and $g_{t\phi}$, the positive $\kappa$ produces a non-decaying $g_{T\phi}$ term. For a general closure, the proposition guarantees $\kappa>0$, $q/r\to-\kappa$, and this rotational tail. The explicit $r^{-4}$ and $r^{-3}$ stress falloffs and the Type-I scale derived below use the parent $p_r=0$ branch. The linear Komar term below follows for the stated smooth finite-mass expansion.
\end{proposition}

The proof follows from Eqs.~\eqref{eq:logu}--\eqref{eq:kappa_closed_general}. The radial NEC makes $u$ nondecreasing, and a positive integral gives $\kappa>0$. Since $m/r\to0$, the identity $q=m-u(r-2m)$ implies $q/r\to-\kappa$. Substitution in the rotating metric gives the rotational limit in Eq.~\eqref{eq:seedtest}. The stress and Komar results for the parent branch are derived in Sec.~\ref{sec:farfield}.

The tail follows from the shared function $f(r)$, independently of the particular mass profile in Eq.~\eqref{eq:massprofile}. That profile sets the numerical scales below.

\subsection*{A seed-level test for the rotating extension}
For this prescription, the asymptotic rotational coefficient after normalizing the time coordinate is
\begin{equation}
 \mathcal{A}_{\infty}\equiv\lim_{r\to\infty}\frac{g_{T\phi}}{\sin^2\theta} =\frac{2a\kappa}{\sqrt{1+2\kappa}}.
 \label{eq:seedtest}
\end{equation}
The spherical seed determines this coefficient without a calculation of the full rotating Einstein tensor. A global isolated exterior with finite angular momentum must have the standard asymptotic rotational falloff, rather than the $O(r^{-1})$ Cartesian cross term produced when $\mathcal{A}_{\infty}\ne0$. Therefore
\begin{equation}
 a\kappa=0\qquad\text{is necessary for such an exterior within this prescription.}
 \label{eq:necessarycondition}
\end{equation}
A source satisfying Proposition~\ref{prop:tail} with $\kappa>0$ fails this test at nonzero spin, regardless of the mass profile. This is a necessary condition, not a sufficient test of source consistency.

\section{Spherical and rotational far-field structure}
\label{sec:farfield}
\subsection{The spherical tail is Schwarzschild after a time rescaling}
Suppose the halo is truncated at $r=R$ so that $m(r)=m_R$ is constant outside $R$. Equation~\eqref{eq:uprime} then gives $u'=0$. Let
\begin{equation}
 \kappa_R=u(R)=\frac{m_R-q(R)}{R-2m_R}.
\end{equation}
Then
\begin{equation}
 q(r)=m_R-\kappa_R(r-2m_R),
\label{eq:qvac}
\end{equation}
and therefore
\begin{equation}
 1-\frac{2q(r)}{r}
 =(1+2\kappa_R)\left(1-\frac{2m_R}{r}\right).
\label{eq:spherical_rescale}
\end{equation}

\begin{proposition}[Spherical vacuum tail]
For the spherical $p_r=0$ seed, any constant-mass exterior generated by Eq.~\eqref{eq:qode} is exactly Schwarzschild with mass $m_R$ after the constant change of time coordinate
\begin{equation}
 T=\sqrt{1+2\kappa_R}\,t.
\end{equation}
\end{proposition}

In spherical symmetry the linear term in $q$ has no physical effect on the exterior: it fixes the time normalization.

Continuing the same rotating prescription outside $R$, Eq.~\eqref{eq:qvac} gives
\begin{equation}
 f(r)=-2\kappa_R r^2+2(1+2\kappa_R)m_R r,\qquad r>R.
 \label{eq:truncated_f}
\end{equation}
The coefficient of $r^2$ survives even though the spherical density is zero outside $R$. Thus the rotated exterior has
\begin{equation}
 \lim_{r\to\infty}\frac{g_{T\phi}}{\sin^2\theta}
 =\frac{2a\kappa_R}{\sqrt{1+2\kappa_R}}.
 \label{eq:truncated_tail}
\end{equation}
For a smooth halo with $m'\geq0$, $m'\not\equiv0$, $r-2m>0$ and $p_r=0$, Eq.~\eqref{eq:uprime} gives $\kappa_R>0$ once the halo has been enclosed. Equation~\eqref{eq:komar_asym} then applies with $\kappa$ replaced by $\kappa_R$. Its nonzero slope rules out a vacuum exterior, where the Komar angular momentum would be constant.

\subsection{Time normalization and the inner boundary}
\label{sec:normalization}
Normalizing the spherical time before constructing the rotating metric replaces $q(r)$ by
\begin{equation}
 \bar q(r)=\frac{q(r)+\kappa_R r}{1+2\kappa_R},
 \label{eq:normalized_seed}
\end{equation}
so that $1-2\bar q/r=(1-2q/r)/(1+2\kappa_R)$. Equation~\eqref{eq:qvac} gives $\bar q=m_R$ for $r>R$. Applying Eq.~\eqref{eq:metric} to $\bar q$ and $m$ would therefore give a Kerr metric outside $R$, with mass $m_R$ and spin parameter $a$.

However, the normalization also changes the inner value. If the original seed satisfies $q(r_{\rm in})=m(r_{\rm in})=M$, then
\begin{equation}
 \bar q(r_{\rm in})-M=
 \frac{\kappa_R(r_{\rm in}-2M)}{1+2\kappa_R}>0.
 \label{eq:inner_normalization}
\end{equation}
Here the inequality uses $\kappa_R>0$ and $r_{\rm in}>2M$. The normalized seed no longer obeys the original inner Kerr condition when inserted into the same rotating prescription. The two spherical descriptions differ only by a time rescaling, but their rotating extensions are physically distinct. For example, the angular velocity of a zero-angular-momentum observer, $\omega_T=-g_{T\phi}/g_{\phi\phi}$, behaves at large $r$ as
\begin{equation*}
 \omega_T^{\rm original}=-\frac{2a\kappa_R}{\sqrt{1+2\kappa_R}\,r^2}+O(r^{-3}),\qquad
 \omega_T^{\rm Kerr}=\frac{2am_R}{r^3}+O(r^{-5}).
\end{equation*}
Both expressions use asymptotically normalized time and the same axial coordinate. For $a>0$, $\kappa_R>0$ and $m_R>0$, the two angular velocities have opposite signs at sufficiently large radius, as well as different radial falloffs. Within this prescription, a constant time normalization alone cannot preserve both the original inner Kerr condition and an isolated Kerr exterior. The rotating prescription or the boundary construction must change.

\subsection{Finite spin changes the far field}
For the original inner-normalized branch with a halo extending to infinity, Eq.~\eqref{eq:massprofile} has the expansion
\begin{equation}
 m(r)=M_\infty-\frac{C_m}{r}+O(r^{-2}),
\qquad
 M_\infty=M+M_H,
\label{eq:m_asym}
\end{equation}
with
\begin{equation}
 C_m=M_H\left(\alpha r_{\rm SP}+2r_{\rm in}\right).
\label{eq:Cm}
\end{equation}
For the parent branch, $u(r)$ approaches a constant
\begin{equation}
 \kappa=\lim_{r\to\infty}u(r).
\end{equation}
Then
\begin{equation}
 \frac{q(r)}{r}\longrightarrow-\kappa,
\end{equation}
so that
\begin{equation}
 g_{tt}\longrightarrow-(1+2\kappa),
\qquad
 g_{t\phi}\longrightarrow 2a\kappa\sin^2\theta.
\label{eq:metric_asym}
\end{equation}
After the same time normalization
\begin{equation}
 T=\sqrt{1+2\kappa}\,t,
\end{equation}
we have $g_{TT}\to-1$, but
\begin{equation}
 g_{T\phi}\longrightarrow
 \frac{2a\kappa}{\sqrt{1+2\kappa}}\sin^2\theta.
\label{eq:gtphi_const}
\end{equation}
A constant rigid rotation cannot remove this term without producing an $O(r^2)$ cross term from $g_{\phi\phi}$. The constant cross term remains after normalizing the time coordinate.

The asymptotic constant is the same one already isolated in Ref.~\cite{YueZhaoQian2026}. Their notation gives $q/r\to-(\mathcal C-1)/2$, so that
\begin{equation}
 \mathcal C=1+2\kappa.
\label{eq:Ckappa}
\end{equation}
Thus the linear branch in their Eqs.~(46)--(47) is exactly the branch tested here. The constant $g_{T\phi}$ term also has a simple Cartesian interpretation. With $x=r\sin\theta\cos\phi$, $y=r\sin\theta\sin\phi$,
\begin{equation}
 d\phi=\frac{-y\,dx+x\,dy}{x^2+y^2},
 \qquad
 \sin^2\theta=\frac{x^2+y^2}{r^2}.
\end{equation}
Therefore $g_{T\phi}\to A\sin^2\theta$ produces Cartesian cross terms $h_{Ti}=O(r^{-1})$. For an isolated stationary source, the finite-angular-momentum part instead falls as $O(J/r^2)$ in the asymptotic expansion \cite{Wald1984}. The $O(r^{-1})$ term is as large, in falloff order, as the Newtonian mass term. Its integrated angular momentum therefore grows with radius. The Komar integral below makes this statement invariant: $J_{\rm K}\propto r$.

\subsection{Stress asymptotics and the Type-I scale}
We evaluate the Einstein tensor of Eq.~\eqref{eq:metric} in the stationary orthonormal frame defined, where $g_{tt}<0$, by
\begin{equation}
 e_{\hat t}=\frac{\partial_t}{\sqrt{-g_{tt}}},\qquad
 e_{\hat\phi}=\frac{\partial_\phi-(g_{t\phi}/g_{tt})\partial_t}
 {\sqrt{g_{\phi\phi}-g_{t\phi}^2/g_{tt}}}.
\label{eq:stationary_frame}
\end{equation}
We set
\begin{equation}
 \rho=T_{\hat t\hat t},
 \qquad
 j=-T_{\hat t\hat\phi},
 \qquad
 p_\phi=T_{\hat\phi\hat\phi}.
\end{equation}
The sign convention for the momentum density $j$ fixes its positive-$\phi$ orientation. The discriminant below is invariant under local Lorentz boosts in the $\hat t$--$\hat\phi$ plane.
For the parent $p_r=0$ branch, the large-radius expansion gives
\begin{align}
 \rho & =\frac{1}{4\pi r^4}\left[
 C_m+\frac{a^2\kappa}{1+2\kappa}
 \left((4+6\kappa)\cos^2\theta-1\right)\right]+O(r^{-5}),
\label{eq:rhoasym}\\
 j & =-\frac{a\kappa\sin\theta}
 {4\pi\sqrt{1+2\kappa}\,r^3}+O(r^{-4}),
\label{eq:jasym}\\
 p_r & =\frac{a^2\kappa\left(1-2\kappa\cos^2\theta\right)}
 {4\pi(1+2\kappa)r^4}+O(r^{-5}),
\label{eq:prasym}\\
 p_\theta & =p_\phi=-p_r+O(r^{-5}).
\label{eq:ptasym}
\end{align}
The $a^2/r^4$ terms are small for the large-$r_{\rm SP}$ benchmark, but they are part of the leading diagonal stress and must be retained in the analytic Type-I estimate.

The Type-I scale measures where the rotating stress tensor loses its local timelike matter rest frame. On the positive $\rho+p_\phi$ branch considered here, the $\hat t$--$\hat\phi$ block admits such an eigenvector when
\begin{equation}
 D=(\rho+p_\phi)^2-4j^2>0,
 \qquad \rho+p_\phi>0.
\label{eq:D}
\end{equation}
For $\rho+p_\phi>0$, this transition also has a direct energy-condition meaning. Choose the null vector $k^{\hat a}=(1,0,0,\operatorname{sgn}j)$ in the stationary orthonormal frame. Then
\begin{equation}
 T_{\hat a\hat b}k^{\hat a}k^{\hat b}=\rho+p_\phi-2|j|.
\label{eq:nec_azimuthal}
\end{equation}
At $D=0$ with $j\ne0$, the eigenvector at the transition is null. Thus $D<0$ is equivalent to violation of the NEC along this azimuthal null direction while $\rho+p_\phi>0$. The transition marks a limit of the local matter interpretation.

From Eqs.~\eqref{eq:rhoasym}--\eqref{eq:ptasym}, define
\begin{equation}
 C_{\rm eff}(\theta)=C_m+\frac{2a^2\kappa}{1+2\kappa}
 \left[2(1+2\kappa)\cos^2\theta-1\right].
\label{eq:Ceff}
\end{equation}
Then $\rho+p_\phi=C_{\rm eff}/(4\pi r^4)+O(r^{-5})$, and the leading transition radius is
\begin{equation}
 \boxed{
 r_{\rm I}(\theta)\simeq
 \frac{C_{\rm eff}(\theta)\sqrt{1+2\kappa}}
 {2|a|\kappa|\sin\theta|}}
\label{eq:rI}
\end{equation}
when $C_{\rm eff}>0$. The correction relative to the $C_m$-only expression is below $2\times10^{-6}$ for the benchmark in Eq.~\eqref{eq:benchmark}, so the quoted transition radii are unchanged at the displayed precision.

Our benchmark is
\begin{equation}
 \frac{a}{M}=0.8,
 \qquad
 \frac{M_H}{M}=10,
 \qquad
 \alpha=0.5,
 \qquad
 \frac{r_{\rm SP}}{M}=10^4.
\label{eq:benchmark}
\end{equation}
The numerical integration gives
\begin{equation}
 \kappa=0.09008899,
 \qquad
 C_m=5.0058\times10^4M^2.
\end{equation}
Evaluating the closed form in Eq.~\eqref{eq:kappa_closed_parent} gives the same value, $\kappa=0.09008899$, providing an independent check of the ODE integration.

As a direct check, we evaluate the $\alpha=2$ example used in Ref.~\cite{YueZhaoQian2026}: $a/M=0.5$, $M_H/M=10$, and $r_{\rm SP}/M=8$. Their Eq.~(48) is the same mass profile used here, while Eq.~(49) defines the prograde ISCO. With the exact Kerr value $r_{\rm ISCO}=4.233M$, we obtain $\mathcal C=4.024$. The parent paper quotes $r_{\rm ISCO}\simeq4.25M$ in this example and reports $\mathcal C=4.00$. Using that rounded inner radius gives $\mathcal C=4.003$. The small difference is therefore explained by the rounded ISCO value. Table~\ref{tab:parentbenchmark} also shows that the Type-I and sign-reversal effects occur at tens to hundreds of $M$ for this parameter set.

\begin{table}[H]
\centering
\caption{Diagnostics for the $\alpha=2$ example of Ref.~\cite{YueZhaoQian2026}, with $a/M=0.5$, $M_H/M=10$, and $r_{\rm SP}/M=8$. The first row uses the exact prograde Kerr ISCO from their Eq.~(49). The second uses the rounded value $r_{\rm ISCO}\simeq4.25M$ quoted in their example.}
\label{tab:parentbenchmark}
\begin{tabular}{cccccc}
\toprule
$r_{\rm in}/M$ & $\mathcal C$ & $\kappa$ & $r_{\rm I}^{\rm full}/M$ & $r_\omega/M$ & $r_J/M$\\
\midrule
$4.233$ & $4.024$ & $1.512$ & $313.1$ & $10.93$ & $20.07$\\
$4.250$ & $4.003$ & $1.501$ & $315.0$ & $10.97$ & $20.13$\\
\bottomrule
\end{tabular}
\end{table}

Table~\ref{tab:rI} compares Eq.~\eqref{eq:rI} with the full 64-bit automatic-differentiation Einstein tensor for our large-$r_{\rm SP}$ benchmark. The two estimates agree within a few percent. The asymptotic derivation and numerical controls are summarized in Appendices~\ref{app:asym} and~\ref{app:numerics}.

\begin{table}[H]
\centering
\caption{Type-I transition radius for the benchmark. The analytic column uses Eq.~\eqref{eq:rI} including the $a^2/r^4$ diagonal-stress terms. The numerical value is obtained from the zero of $D$ in Eq.~\eqref{eq:D}.}
\label{tab:rI}
\begin{tabular}{ccc}
\toprule
$\theta$ & analytic $r_{\rm I}/M$ & full tensor $r_{\rm I}/M$\\
\midrule
$30^\circ$ & $7.545\times10^5$ & $7.394\times10^5$\\
$60^\circ$ & $4.356\times10^5$ & $4.206\times10^5$\\
$90^\circ$ & $3.773\times10^5$ & $3.621\times10^5$\\
\bottomrule
\end{tabular}
\end{table}

\begin{figure}[H]
\centering
\begin{minipage}[t]{0.465\linewidth}
\centering
\includegraphics[width=\linewidth]{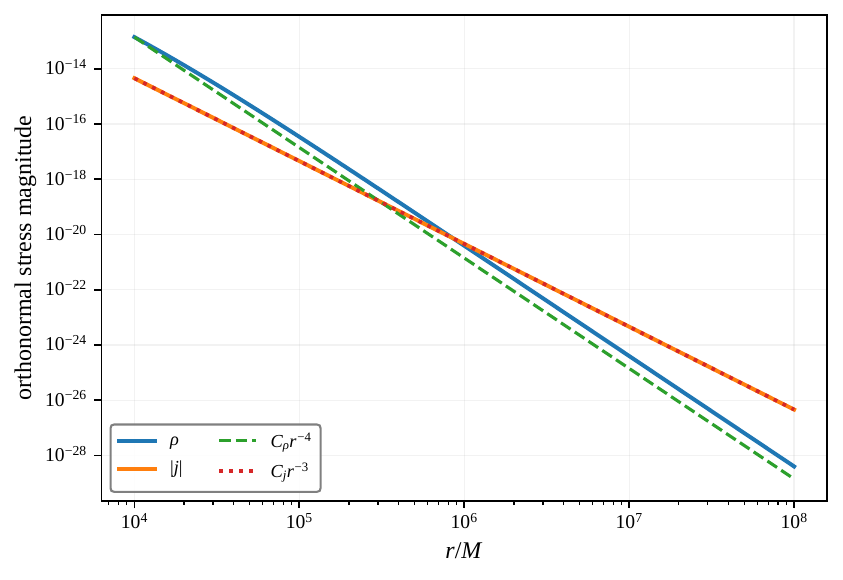}
\end{minipage}\hspace{0.05\linewidth}
\begin{minipage}[t]{0.465\linewidth}
\centering
\includegraphics[width=\linewidth]{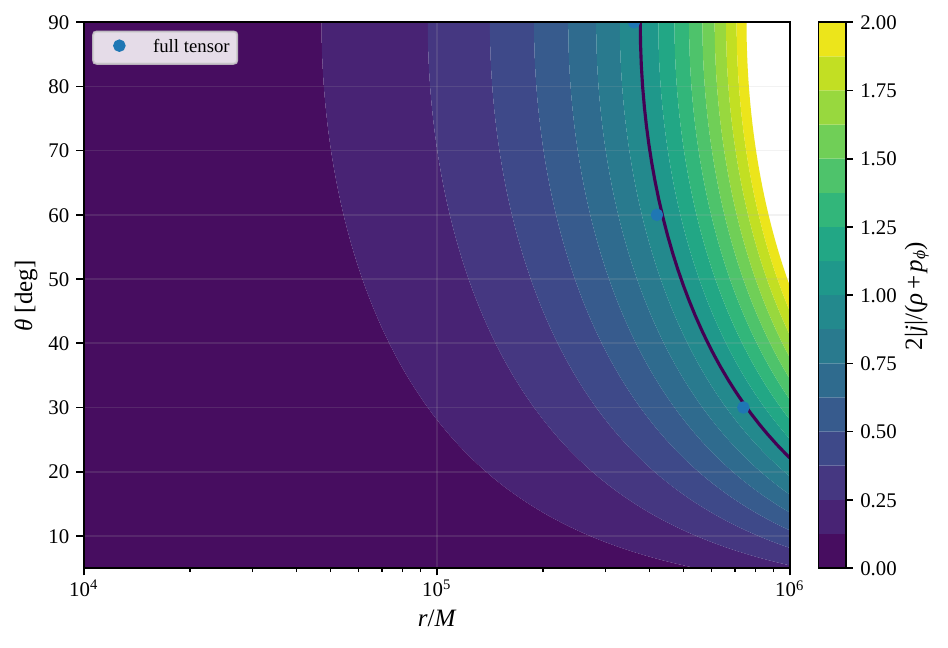}
\end{minipage}
\caption{Far-field stress of the rotating benchmark. Left: the full Einstein tensor at $\theta=60^\circ$ follows the $r^{-4}$ energy-density and $r^{-3}$ momentum-density laws. Right: the leading asymptotic ratio $2|j|/(\rho+p_\phi)$ using the complete $r^{-4}$ diagonal terms. The white contour is the analytic Type-I boundary, and the black-edged markers are the full-tensor transition radii at $30^\circ$, $60^\circ$, and $90^\circ$.}
\label{fig:typeI}
\end{figure}

\begin{figure}[H]
\centering
\includegraphics[width=0.84\linewidth]{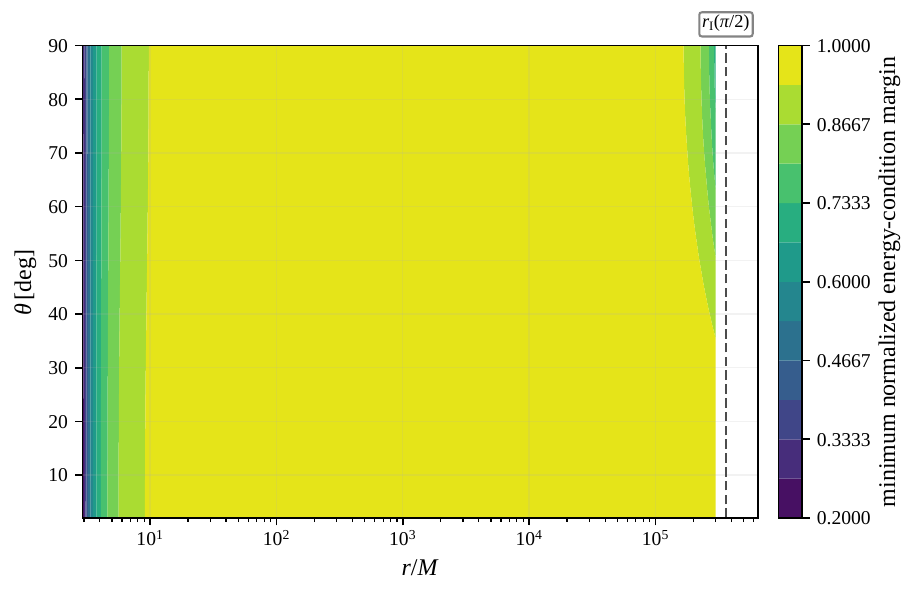}
\caption{Smallest normalized pointwise energy-condition margin in the benchmark bulk, extended to $3\times10^5M$. At each $(r,\theta)$ the plotted quantity is the minimum of the principal-frame NEC combinations and the DEC margin, divided by the principal energy density. All sampled values are positive. The dashed line marks the independently determined equatorial Type-I/azimuthal-NEC boundary at $3.62\times10^5M$; the colored grid stops at $3\times10^5M$ and is not extrapolated across the transition.}
\label{fig:bulkec}
\end{figure}

Figure~\ref{fig:typeI} shows the asymptotic stress scaling and compares the analytic angular Type-I boundary with three full-tensor transition radii. We test the energy conditions up to a radius close to that boundary. On a $125\times45$ grid, with $r_{\rm in}+0.015M\leq r\leq3\times10^5M$ and $2^\circ\leq\theta\leq90^\circ$, every sampled point is Type I and satisfies the NEC, WEC and DEC in the principal frame, using the standard pointwise definitions reviewed in Ref.~\cite{KontouSanders2020}. The smallest normalized DEC margin on the full grid is $0.204$ near the inner cutoff. In the outer extension $10^4M\leq r\leq3\times10^5M$, the smallest normalized margin is $0.710$, at $r=3\times10^5M$ and $\theta=90^\circ$. Figure~\ref{fig:bulkec} shows this tested domain. The equatorial Type-I/azimuthal-NEC boundary lies just beyond it at $3.62\times10^5M$, so no values are extrapolated across the transition.

\subsection{Finite-domain and cold-matter interpretation}
\label{sec:coldDM}
A Type-I rest frame and the tested energy conditions are not enough to identify cold matter. The principal pressures must also be small compared with the rest-frame energy density.

For the spherical $p_r=0$ seed, stress conservation gives
\begin{equation}
 \frac{p_t}{\rho}=\frac{m(r)}{2[r-2m(r)]}>0,
\label{eq:cold_seed_ratio}
\end{equation}
so the tangential pressure is small only away from the relativistic inner region. For the benchmark, Eq.~\eqref{eq:cold_seed_ratio} gives $p_t/\rho=0.075$ at $10M$, $0.010$ at $100M$, and $4.0\times10^{-4}$ at $10^4M$, while it is about $0.55$ just outside the inner cutoff.

For the rotating source, we diagonalized the full stress tensor on the same grid used for Fig.~\ref{fig:bulkec}. Table~\ref{tab:coldpressure} reports the largest principal-pressure magnitude relative to the rest-frame energy density, $\rho_0$, in representative radial ranges. The source is close to a cold anisotropic medium over the intermediate halo region, but not uniformly. In $10M\le r\le10^4M$, the largest principal-pressure magnitude is $6.4\%$ of $\rho_0$; for $100M\le r\le10^4M$ it is below $0.93\%$. The principal azimuthal pressure is slightly negative in part of this finite domain, but there $p_\phi/\rho_0\ge-2.8\times10^{-3}$. Very close to the cutoff the tangential pressure can instead be comparable with $\rho_0$, and toward the far-field transition the negative azimuthal pressure becomes more important. The cold-matter approximation therefore holds only over part of the tested domain.

\begin{table}[t]
\centering
\caption{Cold-matter diagnostic for the rotating benchmark on the tested grid. The quoted value is the maximum of $|p_i|/\rho_0$ over the three principal pressures and all sampled polar angles in each radial interval.}
\label{tab:coldpressure}
\begin{tabular}{cc}
\toprule
radial interval & $\max |p_i|/\rho_0$\\
\midrule
$r_{\rm in}+0.015M\le r\le10^4M$ & $0.80$\\
$10M\le r\le10^4M$ & $0.064$\\
$100M\le r\le10^4M$ & $0.0093$\\
\bottomrule
\end{tabular}
\end{table}

\subsection{Komar angular momentum}
The Komar angular momentum provides an independent geometric test. For the axial Killing vector $\eta=\partial_\phi$, define the Komar angular momentum on a sphere of radius $r$ by \cite{Komar1959}
\begin{equation}
 J_{\rm K}(r)=\frac{1}{16\pi}\int_{S_r}\star d\eta,
\label{eq:komar_def}
\end{equation}
with the orientation fixed so that Kerr gives $J=aM>0$ for $a>0$. The asymptotic metric gives
\begin{equation}
 J_{\rm K}(r)=
 -\frac{2a\kappa}{3\sqrt{1+2\kappa}}\,r+O(1).
\label{eq:komar_asym}
\end{equation}
For $a>0$ and $\kappa>0$, $J_{\rm K}$ becomes negative at sufficiently large radius and its magnitude grows linearly. Because the region $r<r_{\rm in}$ is exactly Kerr, the axial Komar identity gives a Gauss-type balance: $J_{\rm K}(r)-aM$ is the angular momentum carried by the matter between $r_{\rm in}$ and the sphere at $r$. The rotating prescription determines the sign without specifying halo counter-rotation.

\begin{figure}[H]
\centering
\begin{minipage}[t]{0.465\linewidth}
\centering
\includegraphics[width=\linewidth]{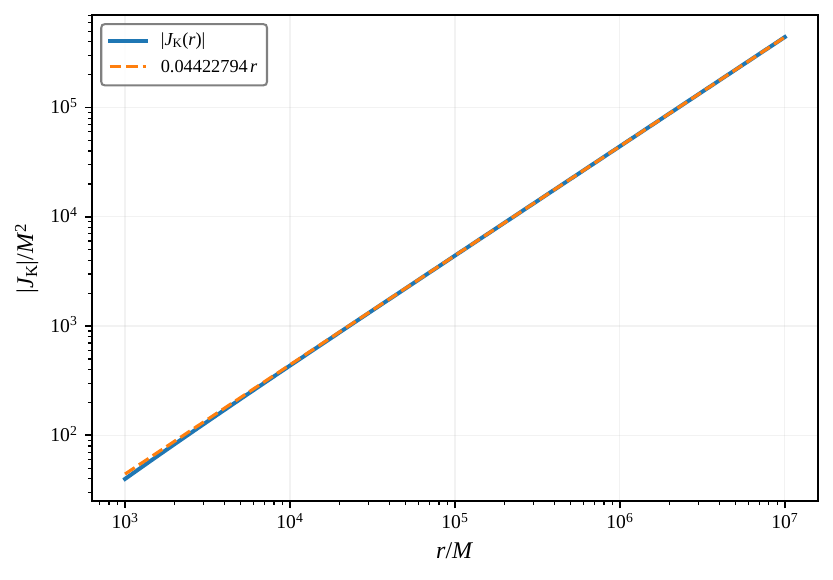}
\end{minipage}\hspace{0.05\linewidth}
\begin{minipage}[t]{0.465\linewidth}
\centering
\includegraphics[width=\linewidth]{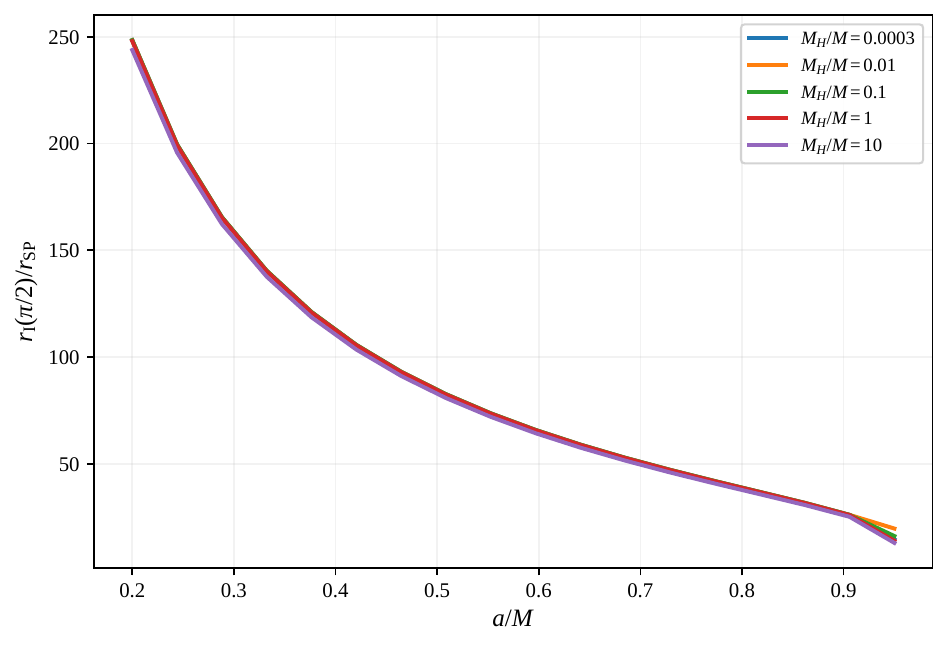}
\end{minipage}
\caption{Left: quasi-local Komar angular momentum of the rotating branch together with its analytic linear asymptote. Right: corrected leading equatorial Type-I scale as a function of spin for several halo masses, including the $a^2/r^4$ diagonal-stress term. For small $M_H$, both $C_m$ and $\kappa$ are approximately linear in $M_H$, so their ratio leaves $r_{\rm I}/r_{\rm SP}$ nearly unchanged. The exact $M_H=0$ limit is Kerr and has no transition.}
\label{fig:komar_scale}
\end{figure}

For the benchmark, the coefficient is
\begin{equation}
 \frac{2|a|\kappa}{3\sqrt{1+2\kappa}}=0.04422794.
\end{equation}
The direct Komar integral agrees with Eq.~\eqref{eq:komar_asym} to about $2\times10^{-5}$ relative at $r=10^7M$. The same implementation returns the constant Kerr value $J=aM$ in the vacuum control. Figure~\ref{fig:komar_scale} compares the direct growth with the analytic tail and also shows the spin dependence of the Type-I scale.

The small-$M_H$ limit is therefore nonuniform. As $M_H$ approaches zero through positive values, the stress amplitude tends to zero, but $C_m/\kappa$ approaches a finite value and the leading transition radius stays at a finite multiple of $r_{\rm SP}$. At exactly $M_H=0$, $\kappa=0$ and the spacetime is Kerr everywhere. The finite limiting radius does not imply a large local effect: the stress amplitude vanishes.

\subsection{Finite-radius frame-dragging and angular-momentum reversals}
\label{sec:reversals}
\begin{figure}[H]
\centering
\includegraphics[width=0.92\linewidth]{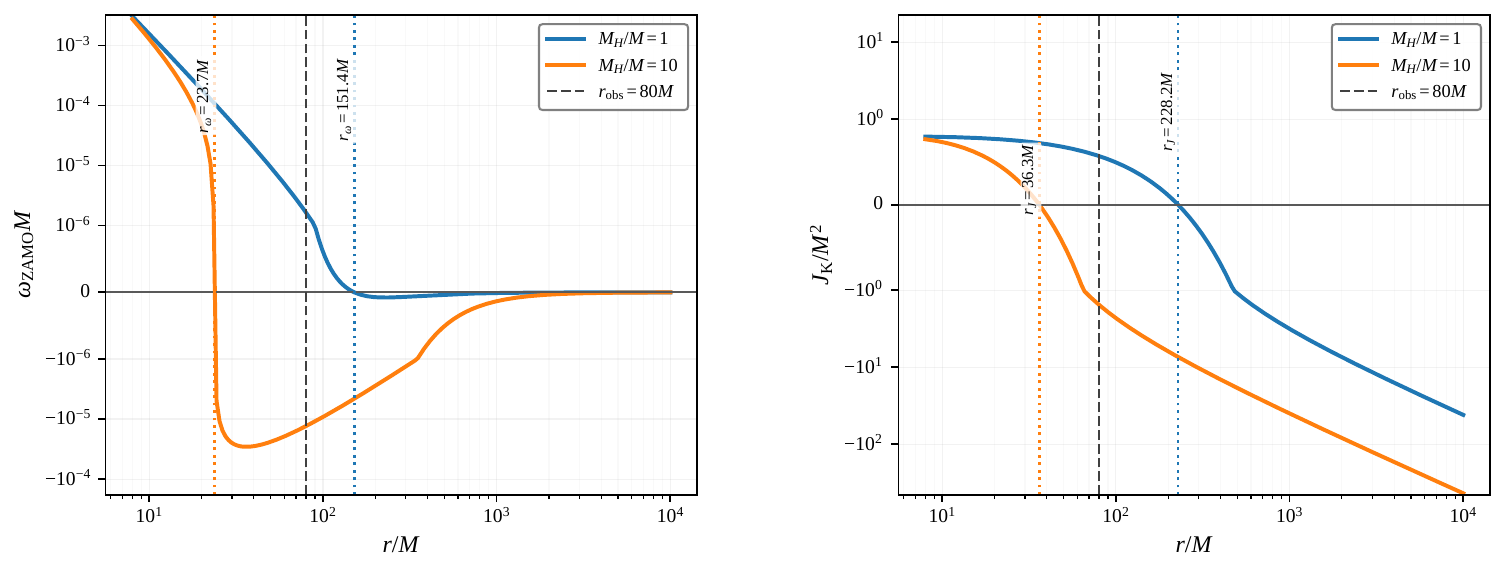}
\caption{Finite-radius sign reversals for $M_H/M=1$ and $10$. Both vertical axes use a symmetric logarithmic scale so that the zero crossings are resolved clearly. Dotted vertical lines mark $r_\omega$ or $r_J$ for each curve, and the dashed line marks $r_{\rm obs}=80M$. For $M_H/M=10$, both reversals occur before $80M$; for $M_H/M=1$, both occur outside it.}
\label{fig:reversals}
\end{figure}

The rotational behavior changes well before the Type-I boundary in the large-halo benchmark. The angular velocity of a zero-angular-momentum observer (ZAMO) is
\begin{equation}
 \omega_{\rm ZAMO}=-\frac{g_{t\phi}}{g_{\phi\phi}}.
\end{equation}
For positive spin, away from the axis and where $g_{\phi\phi}>0$, its sign follows the sign of $q(r)$. We also track the radius where the quasi-local Komar angular momentum crosses zero. Table~\ref{tab:reversals} gives both radii and the values at $80M$, while Fig.~\ref{fig:reversals} displays the zero crossings on symmetric logarithmic axes.

\begin{table}[t]
\centering
\caption{Finite-radius diagnostics for $a/M=0.8$, $\alpha=0.5$, and $r_{\rm SP}=10^4M$. Here $r_\omega$ is the zero of $\omega_{\rm ZAMO}$ and $r_J$ is the zero of $J_{\rm K}$.}
\label{tab:reversals}
\small
\begin{tabular}{ccccc}
\toprule
$M_H/M$ & $r_\omega/M$ & $r_J/M$ & $q(80M)/M$ & $J_{\rm K}(80M)/M^2$\\
\midrule
0.10 & 1304.42 & 1958.87 & 0.952919 & 0.776928\\
0.25 & 542.764 & 815.838 & 0.882134 & 0.742306\\
0.50 & 283.969 & 427.281 & 0.763721 & 0.684566\\
1.00 & 151.424 & 228.183 & 0.525240 & 0.568944\\
10.0 & 23.7166 & 36.2534 & $-4.17659$ & $-1.54630$\\
\bottomrule
\end{tabular}
\end{table}

\begin{figure}[t]
\centering
\includegraphics[width=0.78\linewidth]{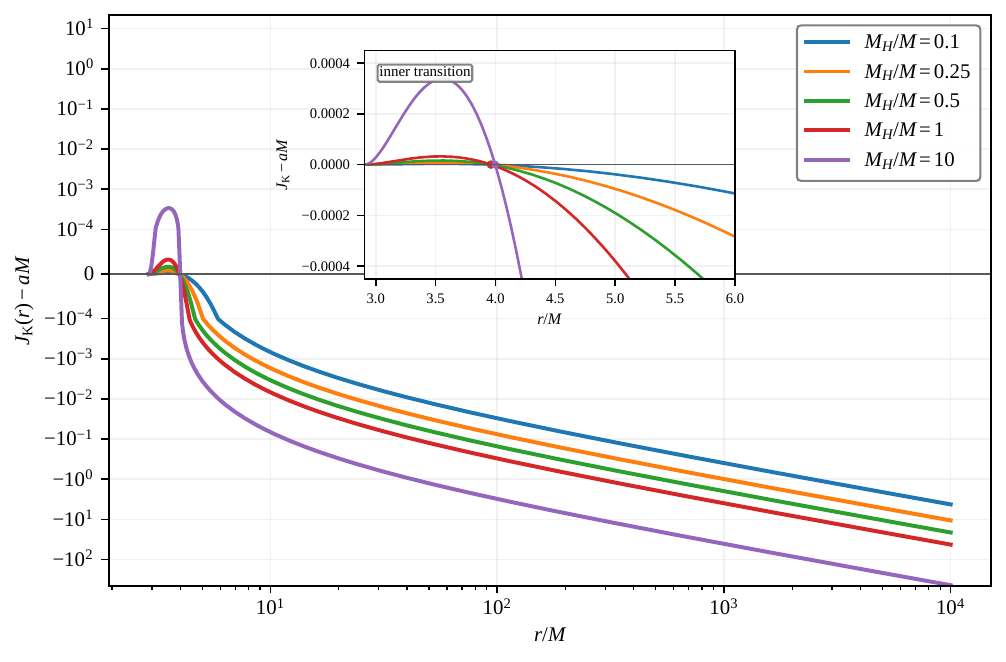}
\caption{Environmental contribution to the quasi-local angular momentum, $J_{\rm K}(r)-aM$, for all five sampled halo masses. The main panel uses a symmetric-logarithmic vertical scale and starts at the inner cutoff. The inset resolves $r_{\rm in}<r<6M$ on a linear scale; the colored points mark the five zero crossings near $4M$. Beyond this short inner transition, the matter contribution is negative. The later zero of the total $J_{\rm K}$ is listed separately in Table~\ref{tab:reversals}.}
\label{fig:envJ}
\end{figure}

The $M_H/M=10$ configuration at $80M$ is therefore a theoretical stress test, not a clean perturbative halo configuration. For $M_H/M\leq1$, the total $J_{\rm K}(80M)$ is still positive, but it is already smaller than the Kerr value $aM=0.8M^2$. At $80M$, $J_{\rm K}-aM<0$ for every nonzero halo mass in Table~\ref{tab:reversals}. Figure~\ref{fig:envJ} follows this difference with radius. Very close to the inner cutoff the difference is small and positive. It changes sign at $r/M=3.9607$, $3.9612$, $3.9621$, $3.9639$, and $3.9975$ for $M_H/M=0.1$, $0.25$, $0.5$, $1$, and $10$, respectively, and is negative at larger radii in the plotted domain. The environmental contribution thus becomes anti-aligned outside a short inner transition. When its magnitude eventually exceeds the black-hole contribution, the total $J_{\rm K}$ changes sign. The sign reversals are regular features of the geometry; they do not establish physical halo counter-rotation.

\subsection{Matching interpretation}
The spherical result above clarifies the interpretation of thin-shell matching \cite{Israel1966}. At $a=0$, for a static shell at $r=R$, the surface energy density is
\begin{equation}
 \sigma=-\frac{1}{4\pi R}\left[\sqrt{1-\frac{2M_+}{R}}-\sqrt{1-\frac{2m(R)}{R}}\right].
\label{eq:shell_sigma}
\end{equation}
Choosing $M_+=m(R)$ gives $\sigma=0$; the exterior time is then rescaled by $T=\sqrt{1+2\kappa_R}\,t$, the same constant normalization appearing in Eq.~\eqref{eq:spherical_rescale}. No surface shell is required when $p_r=0$ is continuous across the boundary. A negative shell found by imposing $M_+=q(R)$ with an identity time map is therefore a property of that restricted identification, not a general property of the matter.

For $a\neq0$, the intrinsic two-geometry of a constant-$r$ shell constrains the spin and the angular sector more strongly, and the $a\to0$ limit of a same-radius stationary identification is degenerate. A physical rotating exterior requires a separate matching calculation. The far-field behavior in Eqs.~\eqref{eq:gtphi_const}--\eqref{eq:komar_asym} applies to the original continuation without such a junction.

\FloatBarrier
\section{Discussion}
\label{sec:discussion}
The finite-halo example in Sec.~\ref{sec:normalization} shows that a finite mass and a vacuum spherical exterior do not guarantee the correct rotational falloff. The choice of time normalization in the spherical seed affects the resulting rotational field. This matters when a rotating metric is built from a spherical matter model.

The example in Ref.~\cite{YueZhaoQian2026} shows the practical importance of this result. For its $\alpha=2$ parameter set, the Type-I transition is near $315M$, and the frame-dragging and total Komar angular momentum reversals occur near $11M$ and $20M$ (Table~\ref{tab:parentbenchmark}). These scales follow from the radial functions of the metric, rather than an imposed outer boundary. Even when a calculation is restricted to a region that admits a matter rest frame, the rotational field may have the opposite sign to that suggested by the inner Kerr spin. Attributing such changes to the physical motion of the halo would require an independent model of that motion. The effect also occurs for the more extended benchmark, whose equatorial Type-I radius corresponds to about $0.07$ pc for Sgr A$^\ast$ and $110$ pc for M87$^\ast$, for masses of $4.3\times10^6M_\odot$ and $6.5\times10^9M_\odot$, respectively. These values illustrate the scale of the obstruction; they are not observational constraints on either object.

Other ways to construct rotating black holes in matter environments need not tie the two metric sectors together in this way. For example, Fernandes and Cardoso solve the stationary axisymmetric field equations for anisotropic matter \cite{FernandesCardoso2025}, while Datta and Singha include the angular velocity of the surrounding medium in a controlled slow-rotation expansion \cite{DattaSingha2026}. The analyses of Kocherlakota and Narayan \cite{KocherlakotaNarayan2024,KocherlakotaNarayan2025} show how separability constrains the possible matter source. Our result identifies a restriction specific to rotating extensions that share the same radial function between the temporal and azimuthal sectors.

The seed condition in Eq.~\eqref{eq:necessarycondition} tests the global interpretation of this family. For an effective metric on a finite domain, the stress tensor must be examined over that domain. The Type-I and NEC tests constrain the local matter interpretation; the sign reversals help identify how the rotational field differs from Kerr. For an isolated system, the outer rotational field must also give a finite limit of the total angular momentum. These tests complement the separability of the geodesic equations.

\section{Conclusions}
\label{sec:conclusions}
We have shown how a spherical seed satisfying the radial NEC can produce a rotational obstruction when it is extended using the metric of Yue, Zhao and Qian. Under the seed assumptions of Proposition~\ref{prop:tail}, the radial NEC fixes the sign of $\kappa$, and the shared radial function in the temporal and azimuthal sectors makes $a\kappa=0$ a necessary condition for an isolated exterior with finite angular momentum. Cutting off the halo does not resolve this problem. Normalizing the spherical seed before rotation gives a Kerr exterior for a truncated halo, but changes the inner boundary condition used in the original construction.

In the untruncated branch, the stress tensor and the Komar integral identify two physical consequences: the loss of the matter rest frame with azimuthal NEC violation, and the linear divergence of angular momentum. The finite-radius sign reversals can precede the rest-frame transition by a wide margin. The example from the original model confirms that these effects are not limited to the extended-halo benchmark. At the same time, our local tests identify regions in which the effective stress tensor has a regular matter rest frame and small principal pressures relative to its energy density.

The spherical matter model, the rotating prescription and the boundary conditions must therefore be tested together. For the family studied here, the seed criterion detects an obstruction before the rotating stress tensor is calculated. The local stress tests then identify sampled regions where the effective geometry admits a matter rest frame.

\section*{Acknowledgments}
This work was supported by Agencia Nacional de Investigaci\'on y Desarrollo (ANID), Chile, through FONDECYT Postdoctorado Grant No.~3260029.

\section*{Data availability statement}
The numerical data and analysis code supporting the findings of this study are available from the corresponding author upon reasonable request.

\section*{Competing interests}
The author declares no competing interests.

\appendix
\section{Asymptotic expansion}
\label{app:asym}
Expanding Eq.~\eqref{eq:massprofile} gives Eq.~\eqref{eq:m_asym} with the coefficient in Eq.~\eqref{eq:Cm}. For the benchmark, direct integration of Eq.~\eqref{eq:uprime} and the closed form in Eq.~\eqref{eq:kappa_closed_parent} both give $\kappa=0.09008899$.

For the parent branch, assuming the finite-mass expansion in Eq.~\eqref{eq:prop_massfall} and sufficiently fast decay for the subleading integral terms, one obtains
\begin{equation}
 m=M_\infty-C_m/r+O(r^{-2}),
 \qquad
 q=-\kappa r+(1+2\kappa)M_\infty-\frac{(1+2\kappa)C_m}{2r}+O(r^{-2}).
\end{equation}
Substituting these expressions into Eq.~\eqref{eq:metric}, applying $T=\sqrt{1+2\kappa}\,t$, and expanding the Einstein tensor gives Eqs.~\eqref{eq:rhoasym}--\eqref{eq:ptasym}. Keeping the $a^2/r^4$ diagonal terms gives $\rho+p_\phi=C_{\rm eff}(\theta)/(4\pi r^4)+O(r^{-5})$. The leading boundary $(\rho+p_\phi)^2-4j^2=0$ then gives Eq.~\eqref{eq:rI}.

The same metric expansion inserted into the Komar integral in Eq.~\eqref{eq:komar_def} gives Eq.~\eqref{eq:komar_asym}. We checked this expression independently by direct numerical integration over coordinate spheres. The Kerr control returns a radius-independent $J=aM$.

\section{Numerical validation}
\label{app:numerics}
The full Einstein tensor is evaluated with 64-bit automatic differentiation. The implementation is tested against exact Kerr vacuum, where the maximum absolute Einstein-tensor component on the validation set is below $3\times10^{-16}$, and against the spherical identity $\rho=m'/(4\pi r^2)$. The rotating-tail grid spans $10^4M\le r\le10^8M$ and $5^\circ\le\theta\le90^\circ$. The Type-I transition is found by interpolation of the invariant discriminant $D$. The finite-domain energy-condition grid used in Fig.~\ref{fig:bulkec} contains 125 radial points and 45 polar angles from $r_{\rm in}+0.015M$ to $3\times10^5M$. The constant-mass continuation was checked by direct substitution into Eq.~\eqref{eq:qode} and by numerical Komar surface integration. The normalized seed in Eq.~\eqref{eq:normalized_seed} also satisfies Eq.~\eqref{eq:qode}, but with the changed inner value in Eq.~\eqref{eq:inner_normalization}.

\printbibliography
\end{document}